\pdfoutput=1
\documentclass[11pt]{article}

\usepackage[letterpaper,margin=1in]{geometry}
\usepackage[T1]{fontenc}
\usepackage{lmodern}
\usepackage{microtype}
\usepackage{amsmath,amssymb,bm}
\usepackage{graphicx}
\usepackage{booktabs}
\usepackage{enumitem}
\usepackage{hyperref}
\usepackage{xcolor}

\hypersetup{
  colorlinks=true,
  linkcolor=blue!50!black,
  citecolor=blue!50!black,
  urlcolor=blue!50!black
}

\newcommand{\KAMM}{\mathrm{KAMM}}

\title{Assessing the Contribution of Local Mechanical Mismatch to\\
Three-Dimensional Mechanical-Property Clustering}
\author{David Mercier\\
  \small Ansys, part of Synopsys, ICME Team at Synopsys Innovation Group, France\\
  \small \href{mailto:dmercier@synopsys.com}{dmercier@synopsys.com}}
\date{}

\begin{document}
\maketitle

\begin{abstract}
Kernel-Averaged Mechanical Mismatch (KAMM) describes local contrast in
elastic-modulus and hardness maps. We formulate its extension to
three-dimensional volumes using exact voxel-grid neighborhoods and compare
clustering with and without KAMM on paired synthetic mechanical fields.
Across five seeded geometries, we vary contrast, noise, shell order and
feature weight. In the high-contrast cases, E/H clustering achieves a higher
mean adjusted Rand index (ARI) than the tested KAMM-augmented configurations.
At very low contrast and nominal noise, order-2 KAMM raises mean ARI from 0.398 to 0.541;
shuffling the descriptor yields 0.395. The control demonstrates the
importance of voxel-wise correspondence in this setting but does not
isolate spatial effects from feature correlations. A second synthetic study
uses six development and ten held-out geometries while varying E/H
distributions and spatial conditions. In its reference condition, mean ARI
increases from 0.222 for E/H to 0.396 with selected 3D KAMM, while simple
3D smoothing of E/H reaches 0.759. An exploratory Ni--SiC indentation
case gives lower agreement with a paired surface-image proxy for unit-weight
3D KAMM than for E/H alone, both before and after lateral interpolation.
Interpolation adds no measured spatial resolution. Image registration and
phase identity remain uncertain, and the measurements do not establish
3D phase recovery.
\end{abstract}


\section{Introduction}

Spatial maps of elastic modulus and hardness provide complementary
information about heterogeneous materials. Unsupervised clustering can turn
these maps into candidate phase assignments, but clusters based only on
mechanical values do not directly account for whether a measurement lies in a
locally uniform region or near a mechanical transition. The problem is
particularly relevant when phases overlap in property space or interfaces
span multiple measurement points.

Kernel-Averaged Mechanical Mismatch (KAMM) summarizes local differences in
the coupled modulus--hardness response \cite{mercier2026}. Appending KAMM to
modulus and hardness gives a three-feature input \((E,H,\KAMM)\). For a
volumetric map, each of these feature vectors belongs to a voxel whose
descriptor is calculated from a three-dimensional neighborhood. These are
separate notions: ``three-feature'' describes the clustering coordinates,
whereas ``volumetric'' describes the sampled spatial domain.
KAMM is an indicator derived from the scalar product \(E H\), not a
conventional constitutive property or an independent measurement. Different
modulus--hardness pairs can share the same product, and local contrast can
reflect boundaries, within-phase gradients, defects, or measurement noise.
It must be interpreted with \(E\) and \(H\), not as a stand-alone phase label.

The neighborhood concept has an analogy to kernel average misorientation
(KAM) and related local-misorientation measures used with electron
backscatter diffraction (EBSD) to study crystallographic variation and
deformation \cite{wright2011,kamaya2007,kamaya2024}. The descriptors are not
interchangeable: EBSD KAM compares crystal orientations, whereas KAMM
compares the scalar products \(E_iH_i\) and \(E_jH_j\)
\cite{mercier2026}.

Three-dimensional material maps can arise from different measurement
pathways. X-ray computed tomography reconstructs internal structure from
projections and requires acquisition and segmentation choices
\cite{maire2014}; nanoindentation tomography instead assembles
depth-dependent mechanical-property maps and has been used to resolve
hardness and modulus gradients \cite{tromas2012}. Digital microstructure
environments support processing and analysis of reconstructed 3D material
data \cite{groeber2014}, and nanoindentation 3D mapping has also been applied
to heterogeneous coatings \cite{wu2021}. These examples motivate volumetric
analysis but do not make the measurement physics or reconstruction
assumptions equivalent.

This manuscript specifies the volumetric neighborhood and illustrates it
with synthetic examples and an exploratory Ni--SiC indentation dataset from
TriDiMap \cite{tridimap}. Related characterization of electroplated Ni--SiC
coatings is reported in \cite{mercier2019nisic}. These examples do not
establish experimental 3D phase recovery or universally improved clustering
accuracy. Local mismatch can also respond to noise, defects, and within-phase
gradients.

\section{Methods}

\subsection{Volumetric measurements and neighborhood descriptor}

Let \(\Omega\) be the voxel grid of an aligned mechanical-property volume.
At voxel \(i\in\Omega\), let \(E_i\) denote elastic modulus and \(H_i\) denote
hardness, expressed in consistent units. Define the coupled scalar
\begin{equation}
  q_i = E_iH_i.
\end{equation}
For voxel index coordinates \(\bm{p}_i\), define the exact Manhattan shell of
order \(r\in\{1,2\}\) as the valid neighboring voxels whose index distance
from \(i\) is \(r\). Let \(\Omega_{\mathrm{valid}}\) be the set of voxels with
finite, positive E/H pairs. For each \(i\in\Omega_{\mathrm{valid}}\), define
\begin{equation}
  D_i^{(r)} =
  \{i\}\cup
  \{j\in\Omega_{\mathrm{valid}}:
    \|\bm{p}_j-\bm{p}_i\|_1=r\}.
\end{equation}
For a valid center \(i\), the volumetric descriptor is
\begin{equation}
  \KAMM_i^{(r)} =
  \frac{1}{|D_i^{(r)}|}
  \sum_{j\in D_i^{(r)}} \lvert q_i-q_j\rvert,
  \label{eq:kamm}
\end{equation}
where \(|D_i^{(r)}|\) includes the center. Its self-difference is zero but
remains in the denominator, consistent with the documented TriDiMap
implementation \cite{tridimap}. Order 1 has at most six neighboring voxels;
order 2 has at most 18 and excludes the order-1 shell. In a 2D map these
counts are four and eight, respectively. For a complete interior 3D shell,
the center-inclusive order-1 average is \(6/7\) of the neighbor-only mean,
and the order-2 average is \(18/19\); boundaries and missing measurements
use the actual valid count.
The dependence of local-misorientation statistics on sampling step and
neighbor distance is also documented for EBSD; here, shell order and voxel
spacing likewise determine the physical neighborhood represented
\cite{kamaya2024}.

\begin{figure}[tbp]
  \centering
  \includegraphics[width=0.7\linewidth]{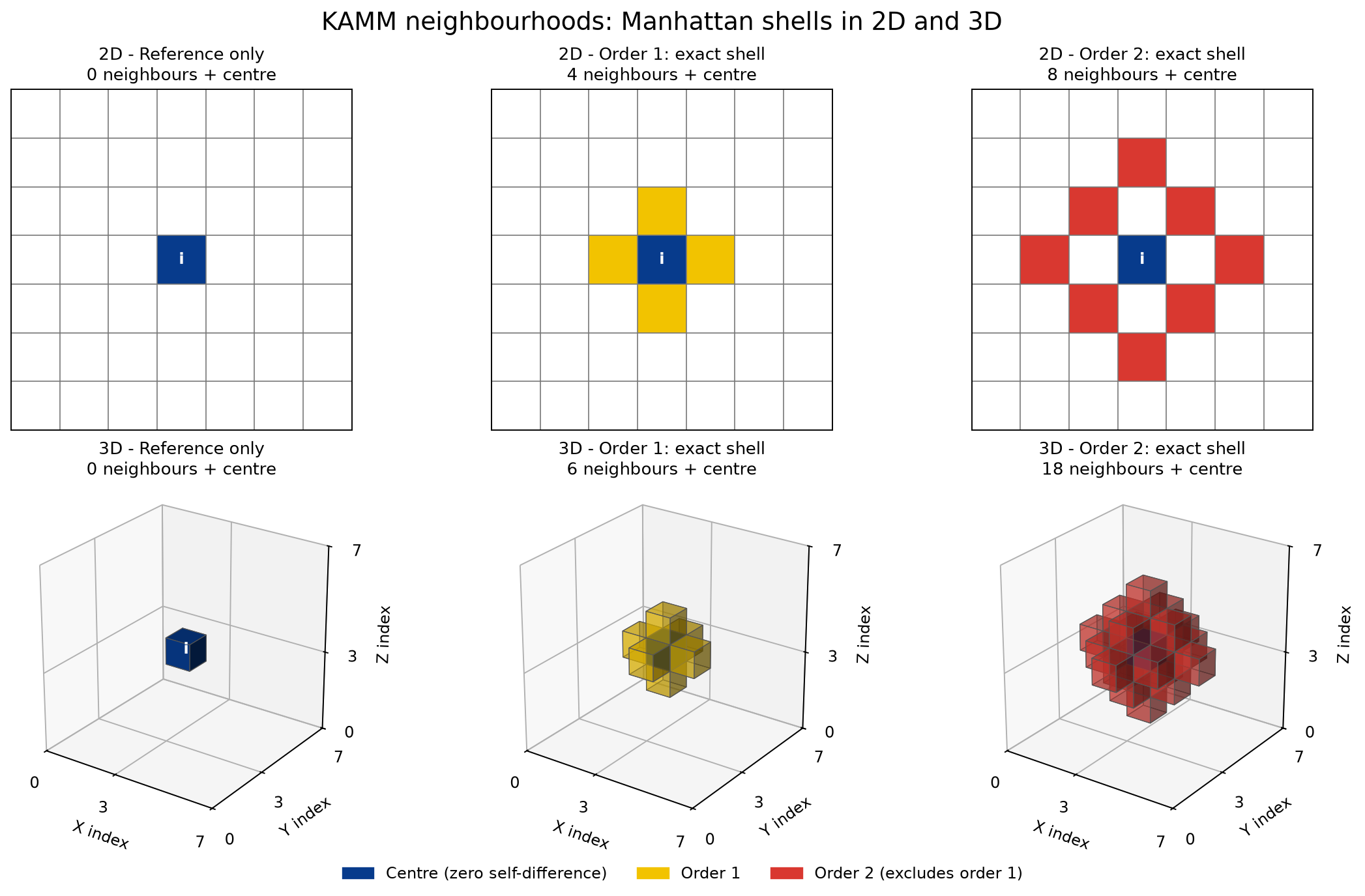}
  \caption{Exact Manhattan shells in 2D and 3D. The center voxel is included
  in the average with zero self-difference. The order-2 shell excludes the
  order-1 shell. Reproduced from the TriDiMap example \cite{tridimap}.}
  \label{fig:shells}
\end{figure}

Only valid, positive E/H pairs contribute to a descriptor. Invalid centers
remain undefined; at boundaries or around missing neighbors, the average
uses the center and the remaining valid shell voxels. A valid center with no
valid shell neighbors therefore has zero mismatch. Shells are defined in
grid-index space, not by physical distance. A zero caused by missing
neighbors must not be interpreted as a homogeneous neighborhood. We
therefore report the valid-neighbor coverage, for valid centers, as
\begin{equation}
  c_i^{(r)}=\frac{|D_i^{(r)}|-1}{N_r},
  \qquad N_1=6,\quad N_2=18.
\end{equation}
Coverage is undefined for invalid centers and equals zero for an isolated
valid center. Boundary truncation and invalid measurements both reduce
coverage. It is an accompanying quality indicator, not a feature used in
the benchmark; all generated measurements are valid, although boundary
coverage can be less than one. If voxel spacing differs along
the axes, equal index offsets need not correspond to equal physical
distances; the shell is not an isotropic physical kernel. E and H units are
specified consistently because \(q_i\) has units of \(\mathrm{GPa}^2\) when
both inputs are in GPa.
Voxel spacing, measurement response or indentation interaction volume, and
KAMM neighborhood size are distinct. A depth step of \(1\,\mu\mathrm{m}\)
does not imply that an indentation resolves an isolated \(1\,\mu\mathrm{m}\)
layer; contact and substrate effects can mix responses over a larger volume.
In experimental applications, measurement resolution must be characterized
independently of voxel spacing and neighborhood size.

\subsection{Synthetic volumetric mechanical-property fields}

We reuse the documented TriDiMap synthetic volumetric-map example
\cite{tridimap}; it is not a tomography reconstruction from measured
projections or indentation measurements. The array shape is
\(24\times24\times16\) in \((Y,X,Z)\) order. Voxel centers are
\(x,y=1,3,\ldots,47\,\mu\mathrm{m}\) and
\(z=0.5,1.5,\ldots,15.5\,\mu\mathrm{m}\). Thus the cell-edge domain is
\(48\times48\times16\,\mu\mathrm{m}\), whereas the center-to-center span is
\(46\times46\times15\,\mu\mathrm{m}\). Fifteen spheres with radii sampled
from 3.5 to 6.5 \(\mu\)m define a nominal binary particle mask \(M\). Their
centers are sampled uniformly over \(x,y\in[0,48]\) \(\mu\)m and
\(z\in[1,15]\) \(\mu\)m; particles may overlap or intersect the volume
boundary. Geometry, radii, and Gaussian noise use fixed seed 2026 for the
illustrations.

The generator defines the filtered mask \(f\) by applying
\texttt{scipy.ndimage.gaussian\_filter} to \(M\), with
\(\bm{\sigma}=(0.55,0.55,1.1)\) voxels in \((Y,X,Z)\) order,
\texttt{mode="reflect"} and \texttt{truncate=4.0}. Given the voxel spacing,
this is a 1.1-\(\mu\)m Gaussian standard deviation in each physical
direction. It creates a synthetic diffuse interface; it is not an
indentation interaction-volume or instrument-resolution model. The
depth-dependent fields, with physical \(z\) in \(\mu\)m, are
\begin{align}
  H &= 2 + c_H f + 0.015z + \epsilon_H,\\
  E &= 60 + c_E f + 0.2z + \epsilon_E,
\end{align}
with \((c_H,c_E)=(2.6,85)\) GPa for high contrast and \((0.5,15)\) GPa for
low contrast. At nominal noise,
\(\epsilon_H\sim\mathcal{N}(0,0.1^2)\) GPa and
\(\epsilon_E\sim\mathcal{N}(0,2^2)\) GPa are independently generated
synthetic perturbations; their standard deviations are multiplied by the
chosen noise scale. The depth coefficients have units of GPa/\(\mu\)m.
For the very-low-contrast setting introduced below, the nominal coefficient-
to-noise ratios are \(c_E/\sigma_E=3.75\) and \(c_H/\sigma_H=2.5\). These
are not the separation of the diffuse mask populations, which also depends
on smoothing, geometry and depth gradients.
These fields are a controlled illustration, not a forward model of
indentation or an experimental map.

For the illustration, the example fits two-cluster K-means to both \((H,E)\)
and \((H,E,\KAMM)\), standardizing each feature set over the same valid
voxels and using 10 initializations and random seed 0. Labels are ordered by
mean hardness. The sphere geometry is a nominal comparison target rather
than a known experimental phase assignment.

\begin{figure}[tbp]
  \centering
  \includegraphics[width=\linewidth]{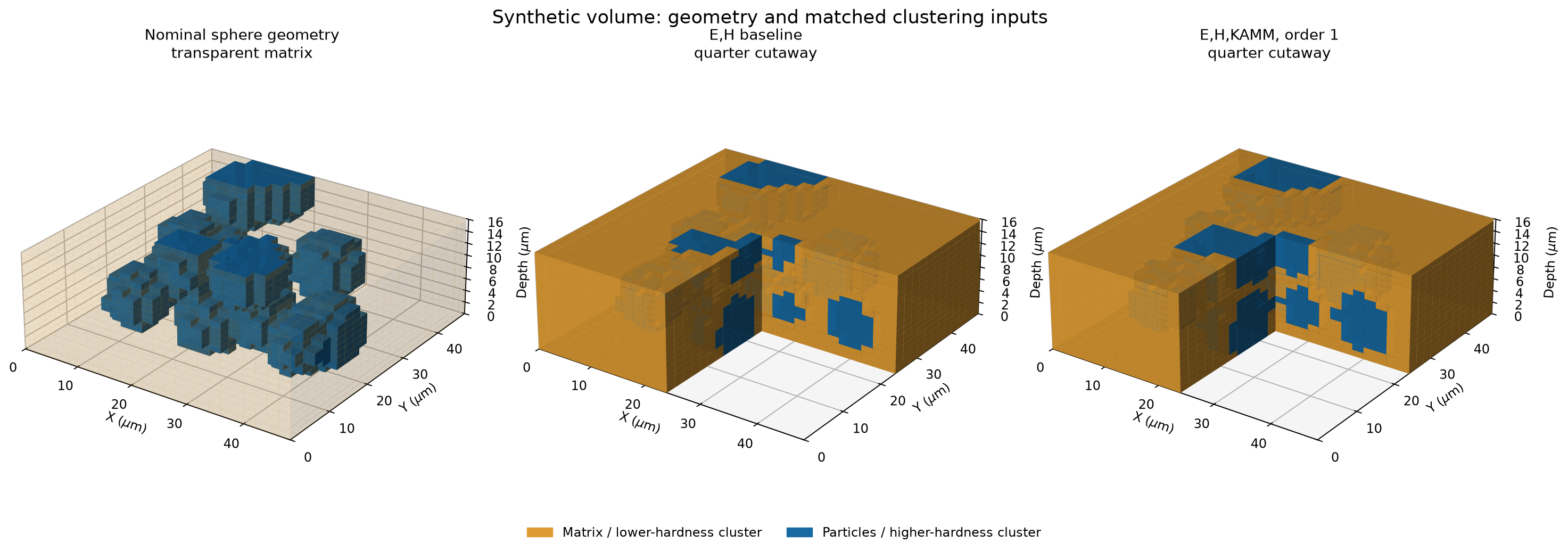}
  \caption{Nominal synthetic sphere geometry (left), matched E,H baseline
  (center), and E,H,KAMM clustering (right). The quarter-volume cutaways
  are rendering choices. The binary geometry is a synthetic comparison
  target, not an experimental phase map or proof of phase identity.
  Generated using TriDiMap \cite{tridimap}.}
  \label{fig:synthetic-rve}
\end{figure}

\subsection{Feature construction and preprocessing}

The baseline and KAMM-augmented feature vectors at each voxel are
\begin{align}
  \bm{x}^{(2)}_i &= (E_i,H_i),\\
  \bm{x}^{(3)}_i &= (E_i,H_i,\KAMM_i^{(r)}).
\end{align}
As a distinct comparator, we use a normalized two-property distance
\[
  d_i^{(r)} =
  \frac{1}{|D_i^{(r)}|}
  \sum_{j\in D_i^{(r)}}
  \sqrt{\left(\frac{E_i-E_j}{s_E}\right)^2+
        \left(\frac{H_i-H_j}{s_H}\right)^2},
\]
where \(s_E\) and \(s_H\) are population standard deviations over the
volume's valid voxels. This is not the published KAMM descriptor; it tests
whether a result depends on the \(E H\) product rather than local
two-property distance. The per-volume fit is descriptive, not a held-out
generalization test. These standard deviations combine within-population
variability and between-population contrast, and therefore also vary with
phase proportions and contrast.
The term ``three-feature'' refers to the number of clustering inputs. Since
\(\KAMM\) is derived from \(E\) and \(H\), it is not an independent
measurement; it adds local spatial context to the mechanical features.
For a volume, feature scaling and the clustering model are fitted jointly
across valid voxels, not independently at each depth. Each selected feature
is standardized over the same valid voxels. All generated values are valid;
no imputation or outlier removal is applied.

\subsection{Benchmark design}

\subsubsection{Primary synthetic comparison}

The comparison uses two-cluster K-means with identical valid voxels,
per-volume standardization, 10 initializations and random state 0 for each
feature set. We compare the E/H baseline with exact-shell KAMM at orders 1
and 2. Two alternative neighborhood features are also evaluated. The first
is the mean normalized E/H distance defined above, over the center and
order-1 shell, with \(s_E\) and \(s_H\) the population standard deviations
over valid voxels in that volume. The second retains
\(\lvert E_iH_i-E_jH_j\rvert\) but averages it over the center and an
unweighted 2-\(\mu\)m Euclidean ball. On the 2-by-2-by-1-\(\mu\)m grid, this
ball contains the four lateral offsets at 2 \(\mu\)m and the four depth
offsets at 1 and 2 \(\mu\)m. This is a sensitivity comparator, not the
TriDiMap index-shell descriptor. It changes both the neighborhood geometry
and the number of neighbors (eight versus six for a full order-1 shell);
differences cannot be attributed solely to physical distance.

We evaluate five seeds (2026--2030), three noise scales (0.5, 1, and 2),
and two contrast settings. Each seed reuses its sphere geometry and
underlying Gaussian draws across noise and contrast settings; the resulting
30 datasets are paired, not 30 independent geometries. Base noise standard
deviations are 0.1 GPa for H and 2 GPa for E. The lower-contrast setting
uses the same generator and noise but changes the coefficients of the
filtered mask from \(2.6\) to \(0.5\) GPa for H and from \(85\) to \(15\) GPa
for E. These illustrative parameters are not a validated material model.
Adjusted Rand index (ARI) and particle Dice compare each clustering with
the binary sphere mask. The cluster whose assignment maximizes voxel agreement
with the mask is taken as the particle class for Dice in all synthetic
studies; the mask is used for evaluation only and ARI is permutation
invariant.
These repeated synthetic realizations quantify variability within the
generator, not generalization across specimens or agreement with physical
phase labels.

\subsubsection{Controlled contrast and feature-weight study}

To investigate whether the effect depends on feature weighting and E/H
overlap, we extend the same paired generator to four contrast settings
\((c_E,c_H)\): high \((85,2.6)\), medium \((35,1.1)\), low
\((15,0.5)\), and very low \((7.5,0.25)\), in GPa. Geometry, filtered mask,
depth gradients, and underlying Gaussian draws are unchanged for each
seed; only the two contrast coefficients and noise scale vary. The two
features therefore remain mechanically correlated through the same
filtered mask. This controlled design includes overlapping E/H populations
but does not sample independent mechanical relationships or morphologies.

For each volume we standardize the three coordinates as before and then
multiply the KAMM coordinate by a fixed weight
\(\lambda\in\{0,0.25,0.5,1\}\), for each shell order. Thus the K-means
distance is
\begin{equation}
  d^2=(\Delta E')^2+(\Delta H')^2+
  \lambda^2(\Delta\KAMM')^2,
\end{equation}
where primes denote within-volume standardized features. Weight zero uses
the original two-feature fit; unit weight reproduces the original
three-feature comparison. Intermediate weights are applied after
standardization, not before it. The fixed grid is reported in full rather
than using the mask to select a weight. The 60 paired datasets (four contrasts, three noise levels, five seeds)
include the 30 primary-benchmark datasets and are used for descriptive
evaluation, not held-out confirmation; a future choice of weight must use
separate development volumes and independent evaluation specimens.

\subsubsection{Shuffled-descriptor control}

For every extended-study dataset and shell order, we generate five random
permutations of the finite KAMM values across voxels, leaving E and H in
place. The control tests whether voxel-wise correspondence between KAMM and
the mechanical fields matters, while preserving the exact KAMM marginal
distribution. KAMM is computed from the original E/H fields before
permutation; E and H themselves are not shuffled. Each shuffled descriptor is
standardized and clustered with the same E/H scaling, K-means settings and weights
\(\lambda=0.25,0.5,1\) as its aligned counterpart. The same permutations
are reused across weights. NumPy's seeded generator uses seed sequence
\((314159,s,c,n,r)\), where \(s\) is the geometry seed, \(c=0,\ldots,3\)
indexes the contrast settings in the order listed above,
\(n=0,\ldots,2\) indexes noise scales \(0.5,1,2\), and \(r\) is shell
order. The 1,800 permutation-level comparisons use the existing 60
datasets, not new independent geometries.

For each geometry and condition, we average the five shuffled scores first,
then calculate the aligned-minus-shuffled difference. The reported mean
and sample standard deviation describe those five geometry-level paired
differences; the permutations are not treated as independent specimens.
Shuffling also disrupts correlations between KAMM and E/H, so this control
does not identify a purely spatial causal effect.

\subsubsection{Distribution and held-out neighborhood study}

We additionally generate isotropic \(24\times24\times16\) volumes with
\(1\,\mu\mathrm{m}\) voxel spacing. Twelve spheres per volume have uniformly
sampled radii from 2.4 to 4.2 \(\mu\mathrm{m}\) and centers in
\([0,24]\times[0,24]\times[1,15]\,\mu\mathrm{m}\). Spheres may overlap or
intersect the boundary. The binary union defines the target mask \(M\), and
its Gaussian-filtered version \(f\) defines a diffuse mechanical transition.
The reference configuration uses a filter standard deviation of
0.8 voxels and
\begin{align}
 E &= 60 + 9f + 0.10z + 4u,\\
 H &= 2 + 0.30f + 0.01z + 0.14v,
\end{align}
where \(z\) is depth in \(\mu\mathrm{m}\), E and H are in GPa, and \(u,v\)
are independent standard-normal noise fields. These choices are illustrative
and do not constitute a validated measurement model.

We change one setting at a time from this reference: E/H phase shifts
\((18,0.60)\) or \((4.5,0.15)\) GPa; E--H noise correlation \(+0.75\) or
\(-0.75\); E or H noise standard deviation 7 or 0.25 GPa; a phase-dependent
noise multiplier \(1+0.8f\); H phase shift \(-0.30\) GPa; H phase shift
\(120/69-2\) GPa, giving equal noiseless endpoint products at \(z=0\);
Gaussian-smoothed noise with a one-voxel standard deviation; depth coefficients
\((0.40,0.04)\) GPa/\(\mu\mathrm{m}\); interface widths 0.35 or 1.50
voxels; and ellipsoids with relative axes \((1.35,0.8,0.9)\) instead of
spheres. In the correlated-noise setting, each independent noise field is
filtered with reflecting boundaries and normalized to zero mean and unit
standard deviation within the volume before combining the fields.
The correlation settings refer to the noise draws, not necessarily the
observed E/H correlation after phase and depth effects.

Six development seeds (4100--4105) and ten disjoint test seeds (5100--5109)
provide independently generated base geometries and noise draws; seeds are
paired across conditions. Ellipsoids use the corresponding sphere centers
and radii but change the geometry. For each condition and separately for
in-plane and volumetric KAMM, we select shell order 1 or 2 and
\(\lambda\in\{0,0.25,0.5,1\}\) by mean development ARI, then freeze that
choice for the ten test volumes. Exact ties favor smaller weights and then
order 1. This condition-specific selection uses development labels and
assumes the condition is known; it is not a generally deployable selection
rule. All fits standardize each test volume without its labels, then fit
K-means within that volume. Thus evaluation is held-out at the geometry and
parameter-selection level, but clustering itself is transductive.

The in-plane descriptor is calculated on each \(xy\) slice, whereas the
3D descriptor uses the full volume. Both use the same isotropic voxels,
candidate shell orders and normalization convention, and all slice features
are pooled into one clustering fit. Selections may differ between the 2D
and 3D methods. Their shells have different numbers of
neighbors, so this comparison does not isolate dimensionality from
neighborhood size. In addition to E/H alone, we compare E/H augmented with
the standardized pointwise product \(EH\) at unit weight and E/H replaced by
their Gaussian-smoothed maps (one-voxel standard deviation in all three
directions). Each comparator uses the same K-means settings and valid voxels.
The product control is not a correlation-matched control for KAMM, and the
smoothed E/H comparator has access to 3D neighbors.
Test summaries report means, sample standard deviations, and paired ARI
differences over ten volumes. The distribution study uses the same
Dice convention as the earlier benchmarks: the cluster-to-mask
assignment that maximizes voxel agreement; the mask is used for evaluation only.

\subsection{Exploratory Ni--SiC indentation data}

TriDiMap provides a \(25\times25\) Ni--SiC indentation workbook, a cached
set of depth curves, and a paired \(25\times25\) binary microscopy image
\cite{tridimap}. The associated Ni--SiC characterization literature is
\cite{mercier2019nisic}; we do not assume that the repository files are
the precise dataset of any particular figure in that publication.
The workbook records lateral positions at 2-\(\mu\)m steps and its summary
properties are averaged over 75--85 nm indentation depth. We use both E and
H curves in the cache. Because its curves follow reverse worksheet order,
each curve is mapped through the numbered workbook sheets to the recorded
coordinates; first depths and additional E/H/depth samples are checked
against the corresponding sheet before use.

We form seven nonoverlapping 5-nm depth bins centered from 55 to 85 nm.
For each bin and indentation, paired finite samples satisfying
\(1<E<1000\) GPa and \(0.05<H<100\) GPa are averaged; these broad
numerical bounds exclude invalid or extreme values but are not a validated
physical quality filter. Bins without admissible pairs remain unassigned.
The original data form a
\(25\times25\times7\) depth-response stack, not seven independent
measurements or a reconstructed 3D phase map. Its 5-nm axial step is
400 times smaller than its 2-\(\mu\)m lateral step. Exact index-shell
neighbors therefore span very different physical distances, and adjacent
depth bins originate from the same indentation curves. The interaction
volumes are not independent material voxels.

For a grid-density sensitivity check, we also interpolate E and H linearly
within each depth plane from 2-\(\mu\)m to 1-\(\mu\)m lateral spacing,
giving a \(49\times49\times7\) grid. Existing measured values are
preserved. An interpolated point uses only its valid contributing
measurements, with weights renormalized; a cell that remains empty, such as an
invalid measured position, takes the mean of its valid lateral
\(3\times3\) neighbors at the same depth. Filled values are not
measurements, and there is no extrapolation beyond the measured raster.
The depth bins are unchanged. Linear interpolation adds no measurements or
independent spatial resolution and can smooth or create apparent gradients.
It also changes both the physical distances represented by index shells and
the distribution of points used in the clustering fit. We recompute KAMM,
standardization and K-means on each full grid; their comparison is therefore
a combined interpolation and neighborhood-scale sensitivity check, not an
isolated test of either effect.

We fit two-cluster K-means jointly to the valid stack, using within-stack
standardization, ten initializations and random state 0. The comparison
includes E/H alone, E/H with pointwise \(EH\), E/H smoothed with a Gaussian
of one grid step in each direction, and E/H with 2D or 3D KAMM at shell
orders 1 and 2. Each added feature has unit standardized weight.
The 2D descriptors are computed slice-wise but clustered jointly; all
methods use the same valid positions within each grid. Smoothing accounts
for missing values by normalizing the filtered valid-value sums by filtered
valid weights; its one-step lateral scale is 2 \(\mu\)m on the measured
grid and 1 \(\mu\)m on the interpolated grid.
Clusters are ordered by mean hardness, not assigned chemical phase identity.

For a separate approximate image comparison, we use only the 80-nm bin
(77.5--82.5 nm) and the provided binary microscopy raster. The raster
ordering follows the workbook's serpentine scan and TriDiMap's
\texttt{rot90} comparison convention, without fitting a transformation to
the outcomes. The indexed image value 255 (black in its palette) is treated
as the putative hard-region proxy, following TriDiMap's binary comparison,
and compared with the higher-hardness cluster. For both grids the image
comparison uses only the same original measurement locations, not the
interpolated positions. We report image-proxy Dice,
precision and recall on common valid pixels, not volumetric phase accuracy.
The image segmentation, physical registration, and chemical identity are not
independently verified here; microscopy represents the surface while
indentation measures a depth-dependent contact response.

We also audit the separately supplied TriDiMap workbook
\path{MTS_example3_5x5_testSlice.xlsx} against the original Ni--SiC
workbook. We compare recorded test coordinates by test number, and
row-aligned numeric displacement, hardness and modulus cells by numbered
sheet, with relative tolerance \(10^{-12}\) and zero absolute tolerance.
The comparison includes numeric instrument sentinel values and does not
assert that every cell is usable. Numeric cells without a numeric counterpart
are counted separately; non-numeric cells are not compared. The source
workbooks and audit outputs are identified in the data-availability statement.

\subsection{Evaluation metrics and spatial analysis}

ARI compares the clustering and binary mask without regard to label
permutation, adjusted for chance under fixed cluster-size margins. Particle
Dice is \(2TP/(2TP+FP+FN)\). For synthetic data, the cluster ID matched to the
mask is the one maximizing voxel agreement. For Ni--SiC, the higher-hardness
cluster is used because chemical phase identity is unverified.
For separately normalized particle and matrix histograms on common bin
edges, let \(p_b^{(1)}\) and \(p_b^{(2)}\) be their bin probabilities.
Their intersection is
\begin{equation}
  O = \sum_b \min\!\bigl(p_b^{(1)},p_b^{(2)}\bigr),
  \qquad 0\leq O\leq 1.
\end{equation}
Empty bins contribute zero. For marginal overlap \(b\) indexes bins of a
single property; for joint overlap it indexes two-dimensional E/H bins.
We use widths of 2 GPa for E and 0.1 GPa for H, with common edges for
both mask populations in each volume and normalization to unit probability.
These empirical intersections depend on binning, sample size and the
synthetic generator; marginal and joint overlap are not interchangeable
or estimates of experimental phase separability.
We report paired differences from the E/H baseline for each seed and
apply the spatial disagreement analysis below to every weight setting.

For the spatial comparison, the order-1 KAMM and E/H predictions are
classified as both correct, corrected by KAMM, made incorrect by KAMM, or
both incorrect relative to the nominal mask. For each voxel we calculate the
Euclidean distance to the nearest opposite-mask voxel center with spacings
\((2,2,1)\,\mu\mathrm{m}\) in \((Y,X,Z)\) order, then use bins
\(d\leq2\), \(2<d\leq4\), and \(d>4\,\mu\mathrm{m}\). These are distances
between voxel centers, not exact distances to a continuous interface.
Because spacing is anisotropic, the number of voxel layers in a bin also
depends on boundary orientation.
Rates are calculated per volume and bin before averaging across the five
seeds; we report sample standard deviations across volumes.

\subsection{Reproducibility and validation limitations}

The code records Python 3.14.4, NumPy 2.5.5, SciPy 1.18.1, and
scikit-learn 1.10.0 in the result CSVs. Five seeds generate geometries and
noise draws that are reused across contrast and noise settings; the 60
datasets are not 60 independent geometries. No independent test set or
experimental phase labels are used in those initial analyses. The subsequent
distribution study has disjoint synthetic development and test seeds.
The Ni--SiC case uses one experimental stack and an approximate surface
image proxy, not a held-out 3D reference. Generalization to materials
requires independent experimental volumes and appropriate reference labels.

\section{Results}

\subsection{Synthetic fields and population overlap}

Figure~\ref{fig:synthetic-rve} shows the synthetic sphere geometry and
cluster assignments. Since both E and H depend on the same filtered mask,
the high-contrast scenario is favorable to conventional E/H clustering.

At nominal noise, the mean marginal histogram intersections across the five
volumes are 0.005 for E and 0.007 for H in the high-contrast setting,
versus 0.050 and 0.161 in the low-contrast setting. These bin-dependent
values indicate increased marginal overlap in the latter; they do not
establish overlap of the joint E/H distributions.

\subsection{Clustering and noise sensitivity}

\begin{table}[tbp]
  \centering
  \footnotesize
  \caption{Synthetic clustering scores at nominal noise scale 1. Values
  are mean \(\pm\) sample standard deviation across five paired geometries.
  The binary sphere mask is not experimental phase truth.}
  \label{tab:benchmark}
  \begin{tabular}{lcccc}
    \toprule
    & \multicolumn{2}{c}{High contrast} & \multicolumn{2}{c}{Low contrast} \\
    Features / neighborhood & ARI & Dice & ARI & Dice \\
    \midrule
    \(E,H\) & \(0.979\pm0.005\) & \(0.988\pm0.003\) & \(0.907\pm0.005\) & \(0.947\pm0.004\) \\
    \(E,H,\KAMM\), shell 1 & \(0.837\pm0.012\) & \(0.910\pm0.009\) & \(0.793\pm0.013\) & \(0.885\pm0.010\) \\
    \(E,H,\KAMM\), shell 2 & \(0.868\pm0.008\) & \(0.927\pm0.006\) & \(0.799\pm0.012\) & \(0.889\pm0.008\) \\
    \(E,H,d^{(1)}\), normalized distance & \(0.810\pm0.015\) & \(0.895\pm0.011\) & \(0.832\pm0.019\) & \(0.907\pm0.013\) \\
    \(E,H,\KAMM\), physical ball & \(0.830\pm0.011\) & \(0.906\pm0.008\) & \(0.783\pm0.014\) & \(0.880\pm0.010\) \\
    \bottomrule
  \end{tabular}
\end{table}

\begin{figure}[tbp]
  \centering
  \includegraphics[width=\linewidth]{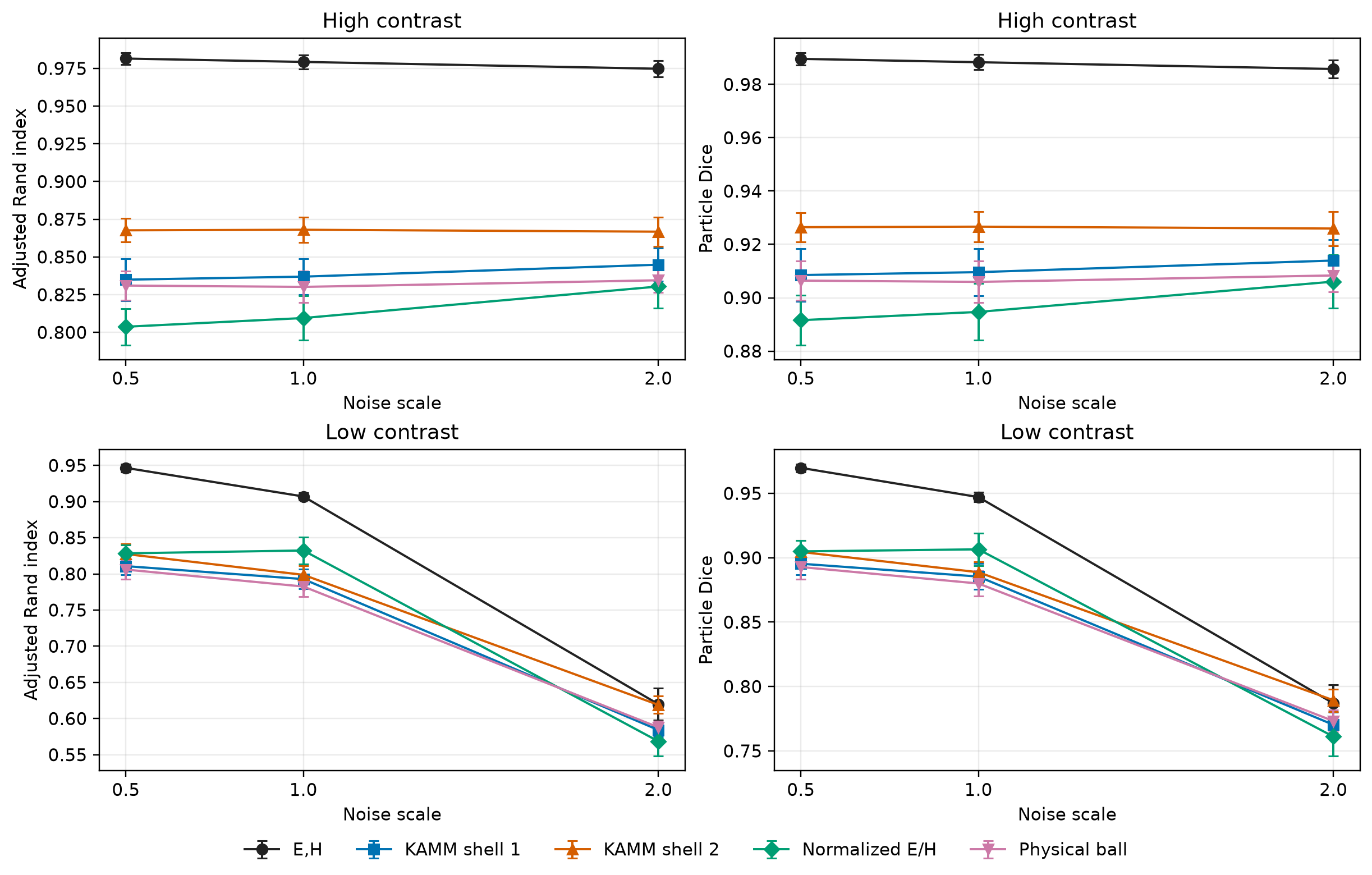}
  \caption{ARI and particle Dice against the nominal mask for the five
  feature configurations across three noise scales and two contrast
  settings. Points and error bars show the mean and sample standard
  deviation over five paired geometries. The vertical scales differ between
  panels. Complete per-seed scores are provided in the accompanying CSV.}
  \label{fig:noise}
\end{figure}

At nominal noise, the E/H baseline outperforms the augmented feature sets on
both metrics for both contrast settings (Table~\ref{tab:benchmark}). At
high contrast, the baseline also has higher mean ARI and Dice across all
three noise levels (Fig.~\ref{fig:noise}). At low contrast and noise scale
2, its mean ARI is 0.6198 versus 0.6189 for order-2 KAMM, while mean
particle Dice is 0.7870 versus 0.7894. These small differences are descriptive
relative to the sample variability (standard deviations 0.0220 and 0.0120
for ARI, and 0.0144 and 0.0087 for Dice, respectively); they do not
establish a performance advantage.

\subsection{Effects of contrast and KAMM weight}

\begin{figure}[tbp]
  \centering
  \includegraphics[width=\linewidth,height=0.7\textheight,keepaspectratio]{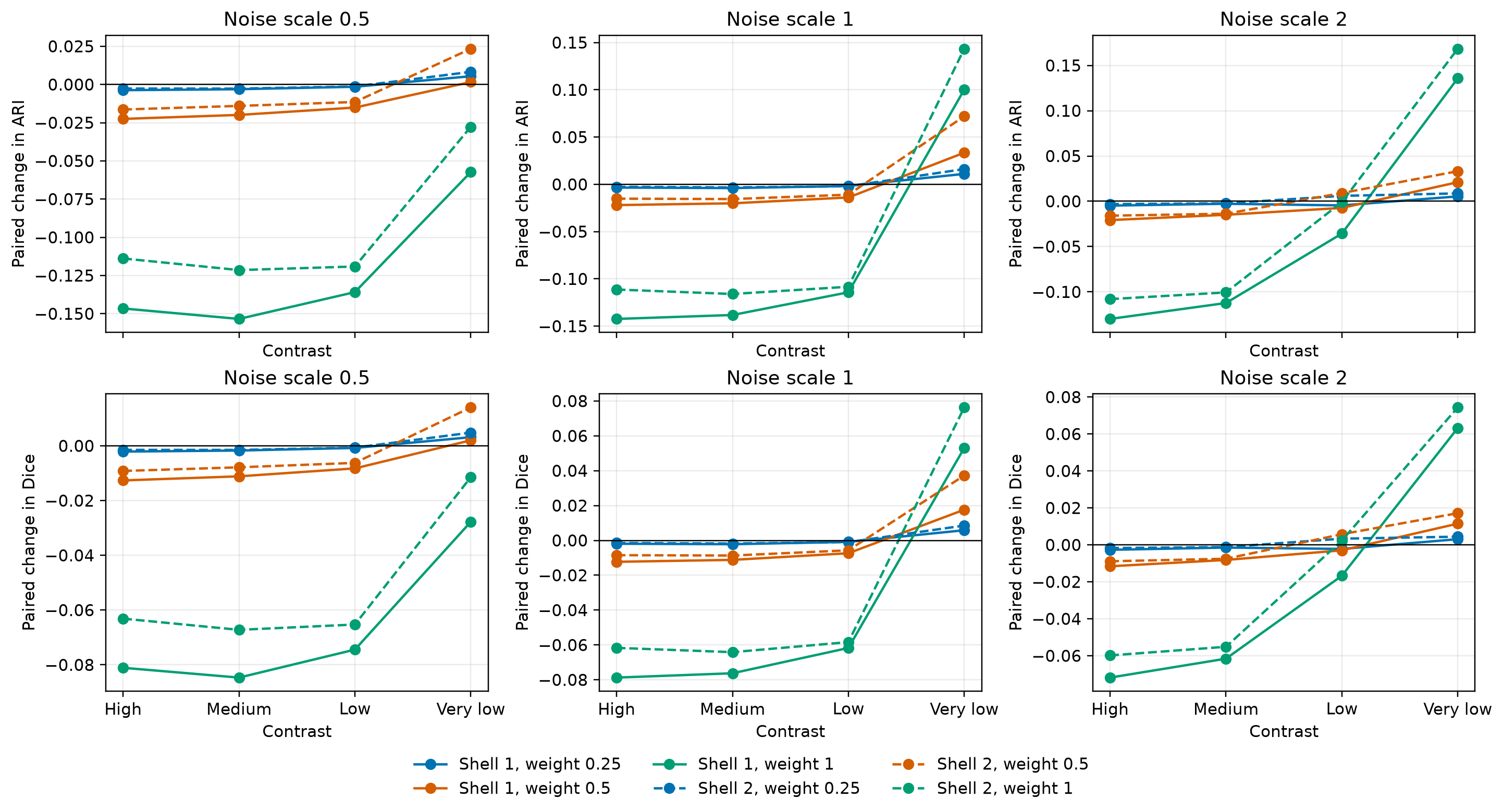}
  \caption{Mean paired changes in ARI and particle Dice relative to the
  E/H baseline across four contrasts, three noise scales, two shell orders,
  and nonzero fixed KAMM weights. Each mean uses the same five paired
  geometries. Vertical scales differ across panels; uncertainty and
  individual scores are available in the accompanying CSV.}
  \label{fig:weight}
\end{figure}

At nominal noise, the mean joint E/H histogram intersection is 0.004,
0.009, 0.040, and 0.202 for high, medium, low, and very low contrast,
respectively. This bin-dependent measure confirms increasing overlap in
these synthetic settings, not a general relation between overlap and
performance. Figure~\ref{fig:weight} reports paired changes at every tested
weight, shell order, and noise level. At high and medium contrast, the
tested nonzero weights reduce mean ARI relative to the baseline. At very
low contrast, behavior depends strongly on noise and weight.

For example, at nominal noise, order-2 KAMM with \(\lambda=1\) increases
mean ARI from \(0.398\pm0.031\) to \(0.541\pm0.017\) and mean Dice from
\(0.670\pm0.021\) to \(0.746\pm0.013\). The mean paired changes are
\(0.143\pm0.021\) for ARI and \(0.076\pm0.011\) for Dice; ARI increases
in all five paired geometries. Here the uncertainties are sample standard
deviations of five paired differences, not confidence intervals. At noise
scale 0.5, however, the same
unit-weight order-2 configuration has lower mean ARI than the baseline,
whereas weight 0.5 has higher mean ARI
(\(0.716\), \(0.743\), and \(0.767\), respectively). These examples are
descriptive comparisons, not independently validated weight selections.
Full scores and spatial disagreement counts are available in the CSV files.

\subsection{Aligned versus shuffled KAMM}

At very low contrast and nominal noise, the mean ARI for aligned order-2
KAMM with \(\lambda=1\) is \(0.541\), versus \(0.395\) after shuffling and
\(0.398\) for E/H alone. The aligned-minus-shuffled
ARI difference is \(0.146\pm0.021\), and the corresponding Dice difference
is \(0.078\pm0.012\), with a positive ARI difference in all five geometries.
At high contrast and nominal noise, aligned order-2 KAMM instead scores
lower than its shuffled control. These results depend on alignment in this
synthetic comparison, but cannot distinguish spatial information from
correlations between the descriptor and E/H.

\subsection{Spatial distribution of disagreements}

At nominal noise, order-1 KAMM makes incorrect an average of 12.61\% of
voxels in the high-contrast \(d\leq2\,\mu\mathrm{m}\) bin that the baseline
classifies correctly, while correcting 0.08\% of voxels in that bin. In the
low-contrast setting these rates are 9.15\% and 2.17\%, respectively.
For high contrast, no changed assignments were observed in the two bins
with \(d>2\,\mu\mathrm{m}\). In the low-contrast setting, some changes
also occur farther from the mask boundary.
These observations support a connection between order-1 disagreement and
the discretized synthetic interface in this generator, but do not by
themselves establish the mechanism of clustering errors or generalize to
experimental phase boundaries.

\subsection{Held-out distribution and neighborhood comparisons}

In the reference condition, the
development-selected 3D shell-2 descriptor at unit weight increases
held-out mean ARI from 0.222 for E/H alone to 0.396; in-plane KAMM reaches
0.383, whereas smoothed E/H reaches 0.759 (Table~\ref{tab:distribution}).
The development selection for high contrast gives zero KAMM weight for
both dimensions, so their held-out scores equal the E/H baseline.

Across the 15 paired conditions, the selected 3D method has a higher mean
test ARI than pointwise E/H in 12, an equal mean in one, and a lower mean in
two. It has a higher mean than selected in-plane KAMM in 13 conditions, an
equal mean in one, and a lower mean in one. These counts describe the
specified settings and do not establish statistical significance. The
same ten test seeds recur across conditions, which are not independent.
Moreover, the two KAMM methods may have different development-selected
weights and have unequal shell populations. The evaluation is condition-specific
and transductive: each condition receives its own selected configuration, the
condition is assumed known, and K-means is refitted on every test volume. It
therefore shows transfer of selected settings to new geometries from the same
generator family, not a universally transferable clustering model.

\begin{figure}[tbp]
  \centering
  \includegraphics[width=\linewidth,height=0.7\textheight,keepaspectratio]{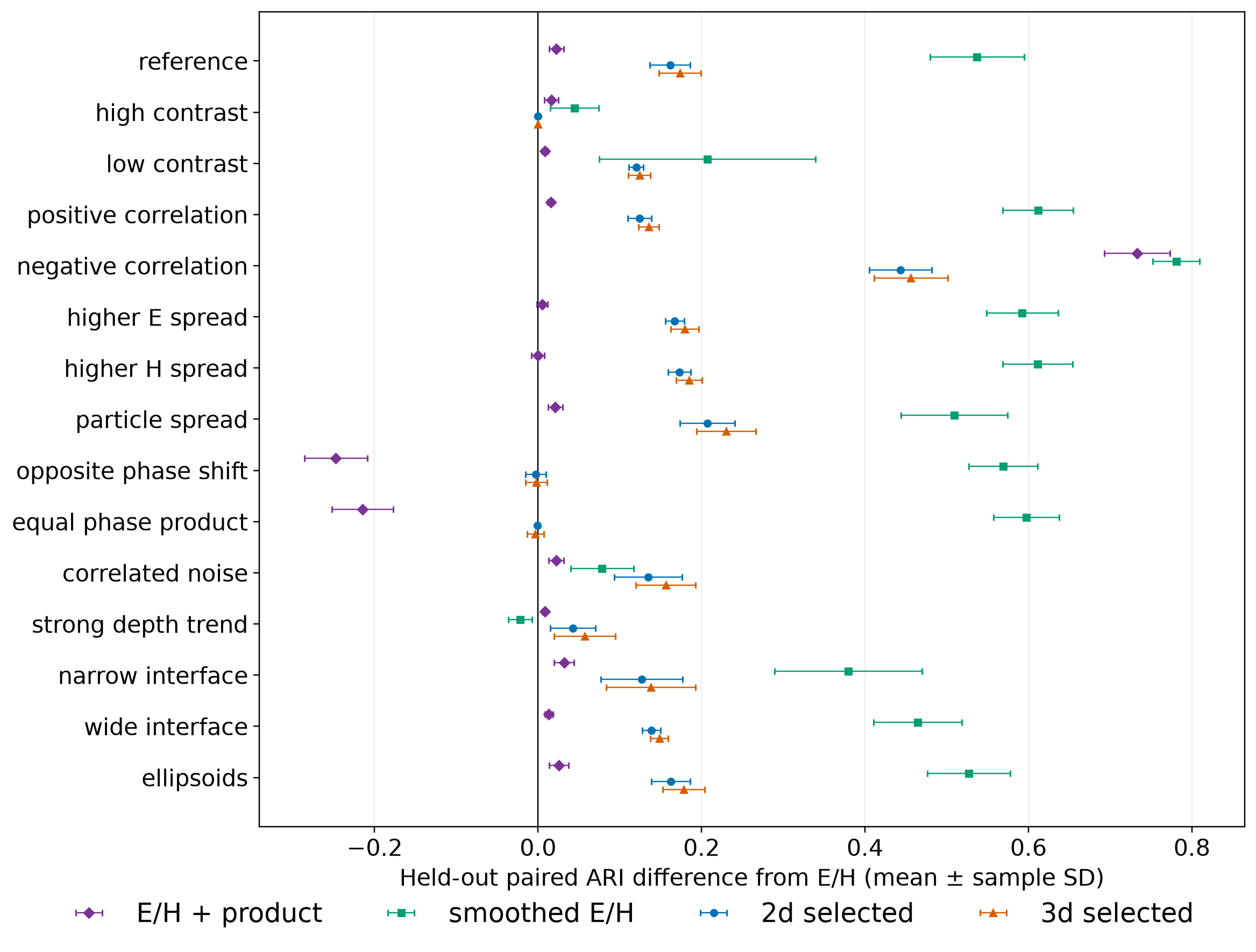}
  \caption{Paired held-out ARI changes from pointwise E/H across the 15
  synthetic conditions. Markers and bars give the mean and sample standard
  deviation of differences over ten test volumes, not confidence intervals.
  In-plane and 3D KAMM settings are selected separately using six development
  volumes. A zero selected weight produces the E/H baseline.}
  \label{fig:distribution}
\end{figure}

The spatial smoothing control with a fixed one-voxel standard deviation
exceeds development-selected 3D KAMM in 13 of the 15
conditions; this compares two practical processing pipelines and does not
isolate the contribution of local mechanical mismatch. KAMM scores higher in the spatially correlated-noise and
strong-depth-trend conditions (Fig.~\ref{fig:distribution}). These two
comparisons do not establish general superiority under correlated noise or
drift. The nonspatial product control also matters: under negative E/H
noise correlation its mean ARI is 0.733, compared with 0.456 for selected
3D KAMM. In the equal-endpoint-product condition, both selected KAMM
variants are close to the E/H baseline, while the unit-weight product
control reduces mean ARI to approximately zero. These observations show
that distributional assumptions and comparator choice can change the
interpretation; they do not isolate the causal contribution of spatial
information.

\begin{table}[tbp]
  \centering
  \caption{Held-out mean ARI across ten paired synthetic volumes.
  KAMM shell and weight are selected separately by dimension on six
  development volumes. Product is the pointwise \(EH\) feature; smooth is
  Gaussian-smoothed E/H. The high-contrast KAMM selection has zero weight
  and is therefore identical to E/H. Full per-volume results and selections
  for all 15 conditions are supplied in the CSV files.}
  \label{tab:distribution}
  \begin{tabular}{lccccc}
    \toprule
    Condition & E/H & Product & Smooth & 2D KAMM & 3D KAMM \\
    \midrule
    Reference & 0.222 & 0.244 & 0.759 & 0.383 & 0.396 \\
    High contrast & 0.787 & 0.803 & 0.832 & 0.787 & 0.787 \\
    Low contrast & 0.049 & 0.057 & 0.256 & 0.169 & 0.173 \\
    Negative noise correlation & 0.000 & 0.733 & 0.781 & 0.444 & 0.456 \\
    Equal endpoint product & 0.215 & 0.000 & 0.812 & 0.214 & 0.212 \\
    Spatially correlated noise & 0.228 & 0.251 & 0.307 & 0.363 & 0.385 \\
    Strong depth trend & 0.068 & 0.077 & 0.047 & 0.111 & 0.125 \\
    \bottomrule
  \end{tabular}
\end{table}

\subsection{Ni--SiC depth-response comparison}

The separately supplied slice-test workbook contains a single line of
25 positions, not a \(5\times5\) lateral grid. Its positions and 22,521
shared numeric cells match the larger workbook, and Test 001 has no usable
curve in the fixture. It is not treated as an independent experiment.

\begin{figure}[tbp]
  \centering
  \includegraphics[width=\linewidth,height=0.7\textheight,keepaspectratio]{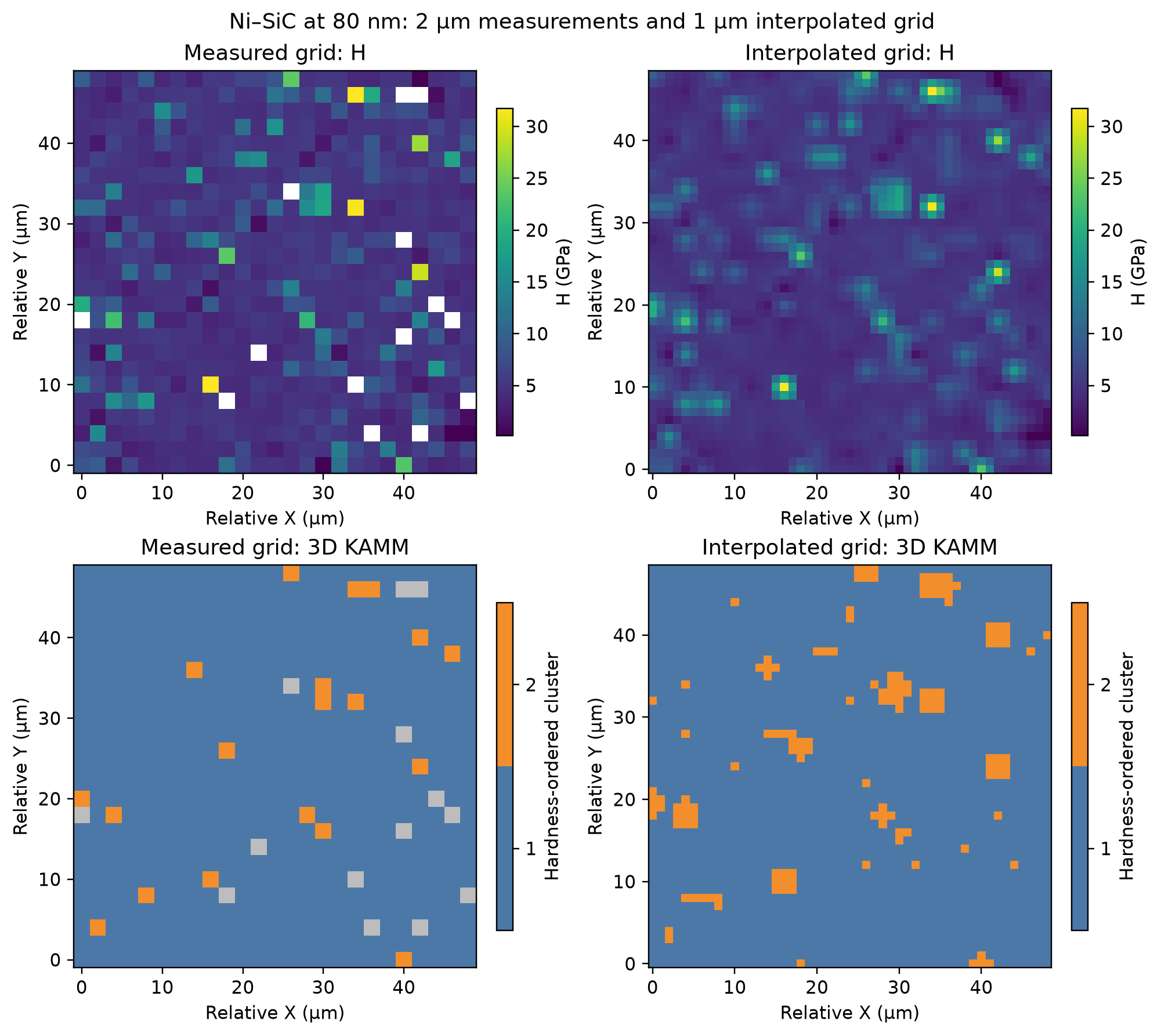}
  \caption{Hardness and 3D shell-2 KAMM clustering at 80 nm on the
  measured 2-\(\mu\)m grid and the linearly interpolated 1-\(\mu\)m grid.
  White or gray cells on the measured grid are unassigned; the interpolated
  grid has gaps filled from valid neighbors. Interpolated pixels are not new
  measurements; the depth axis is indentation displacement.}
  \label{fig:nisic-interpolation}
\end{figure}

\begin{figure}[tbp]
  \centering
  \includegraphics[width=\linewidth]{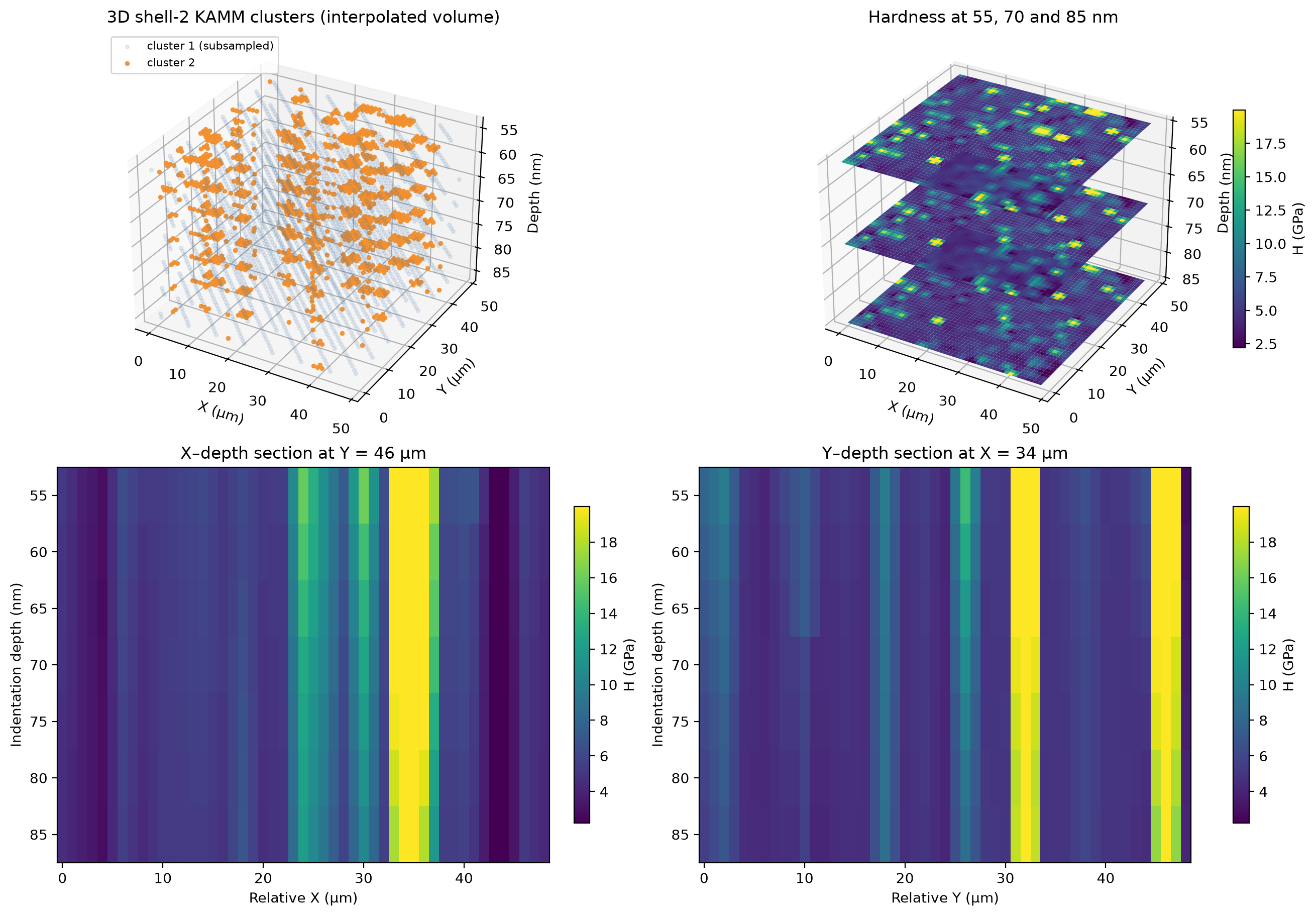}
  \caption{\textbf{Indentation-depth response, not a physical volume.}
  Interpolated Ni--SiC stack (1-\(\mu\)m
  lateral grid, 55--85 nm indentation depth in 5-nm steps). Top left:
  3D shell-2 KAMM clusters (cluster 1 subsampled for legibility). Top right:
  hardness at three depths. Bottom: hardness cross-sections through the depth
  axis. The depth axis is indentation displacement, not a reconstructed
  physical coordinate. Vertical streaks reflect repeated depth responses from
  the same indents.}
  \label{fig:nisic-volume}
\end{figure}

The screened stack contains 4,297 valid position--depth bins out of 4,375;
the other 78 remain unassigned. For the 80-nm bin, 611 of 625 raster
positions are valid; the gap-filled interpolated stack has all 16,807 grid
positions assigned. Figure~\ref{fig:nisic-interpolation} compares the original
and interpolated maps, and Figure~\ref{fig:nisic-volume} shows the full depth
stack in three dimensions. Across the 4,297 original valid position--depth bins,
reclustering the interpolated grid changes 6.54\% of hardness-ordered E/H
labels and 5.03\% of 3D shell-2 KAMM labels. These bins include repeated
depth responses from the same indents.

At 80 nm, the image proxy has 132 putative hard-region pixels among the
611 valid original positions. All image-proxy metrics are evaluated at these
same original measurement locations, regardless of the grid used for
clustering. E/H image-proxy Dice changes from 0.152 on
the measured grid to 0.248 after interpolation and reclustering; 3D shell-2
KAMM changes from 0.079 to 0.160 (Table~\ref{tab:nisic}). These changes
do not establish increased resolution or improved phase identification.
They combine interpolated-point weighting, changed index-shell distances,
feature standardization and refitting. The image is an approximate surface
proxy, not registered 3D phase truth.

\begin{table}[tbp]
  \centering
  \caption{Ni--SiC image-proxy comparison at the same 611 original positions
  in the 80-nm bin. Each clustering is fitted over its full grid. KAMM is
  3D shell 2 with unit feature weight. Smoothing uses one grid step, so its
  lateral physical scale differs between grids. Registration and phase
  identity are uncertain; no parameter is selected using this image.}
  \label{tab:nisic}
  \begin{tabular}{llccc}
    \toprule
    Grid & Method & Image Dice & Precision & Recall \\
    \midrule
    Measured & E/H & 0.152 & 0.333 & 0.098 \\
             & Smoothed E/H & 0.369 & 0.342 & 0.402 \\
             & 3D KAMM & 0.079 & 0.316 & 0.045 \\
    Interpolated & E/H & 0.248 & 0.333 & 0.197 \\
                 & Smoothed E/H & 0.287 & 0.352 & 0.242 \\
                 & 3D KAMM & 0.160 & 0.326 & 0.106 \\
    \bottomrule
  \end{tabular}
\end{table}

\clearpage

\begin{figure}[tbp]
  \centering
  \includegraphics[width=\linewidth,height=0.7\textheight,keepaspectratio]{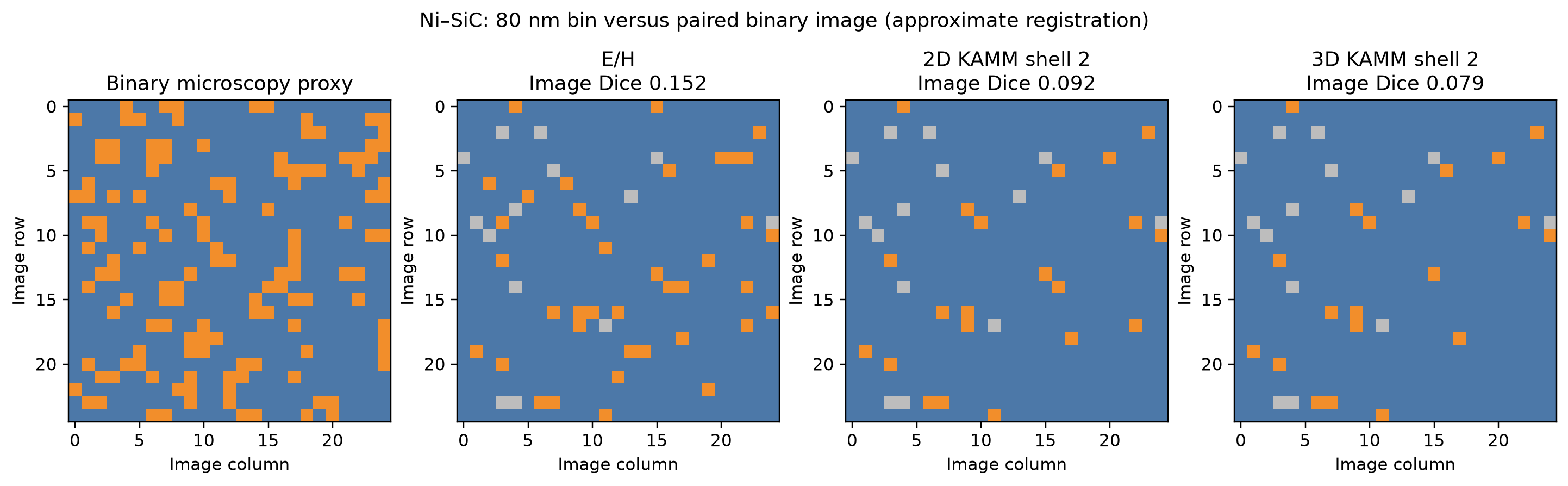}
  \caption{The paired binary surface-image proxy and three cluster maps at
  80 nm on the original 2-\(\mu\)m grid, in the image-comparison
  orientation. Orange denotes the
  image's putative hard-region class or the higher-hardness cluster; gray
  denotes excluded measurements. The shown Dice values compare with the
  image proxy, not independently verified chemical phase labels.}
  \label{fig:nisic-image}
\end{figure}

\section{Discussion}

KAMM adds local context to a point-wise mechanical feature representation.
This can be useful when points in a transition region have mechanical values
that overlap with those of a bulk phase, because their neighborhood may still
be mechanically heterogeneous. Whether that information improves a particular
segmentation is an empirical question that depends on phase morphology,
sampling, noise, neighborhood scale, and clustering assumptions.

The descriptor has limitations. A large mismatch can arise from a phase
boundary, a graded interphase, an intraphase gradient, an isolated defect, or
measurement noise. Conversely, two adjacent phases with similar values of
\(E H\) may produce a small mismatch despite a change in phase identity.
Because the product \(E H\) combines two measurements into one scalar,
different pairs of modulus and hardness can yield similar products. KAMM
should therefore be interpreted alongside the original \(E\) and \(H\)
features, not as a stand-alone phase label.

The synthetic results show that contrast, feature weight and comparator
choice matter. KAMM improves some low-contrast cases but not the
high-contrast baseline, and smoothing is stronger in most held-out
conditions. The two approaches have different objectives: KAMM characterizes
local mechanical heterogeneity, which can be informative at interfaces,
whereas smoothing suppresses local fluctuations in the underlying properties.
A descriptor can therefore be useful for characterizing transitions without
improving binary phase segmentation. Shuffling breaks both spatial alignment and E/H--KAMM
correlations, so it does not isolate a causal spatial effect. The synthetic
conditions are paired, and the held-out volumes still come from the same
generator family; the selected weights do not establish experimental
generalization.

The exact-shell definition is reproducible but operates in index space.
Anisotropic spacing changes the physical distances represented by a shell,
and the physical-ball comparator also changes the number of neighbors.
For Ni--SiC, interpolation halves lateral grid spacing while leaving the
depth step at 5 nm, so the lateral-to-depth step ratio falls from 400:1 to
200:1. Indentation depth is not a physical coordinate equivalent to lateral
position: the stack is a depth-response stack, not a reconstructed 3D
microstructure. Experimental 3D KAMM therefore mixes lateral mechanical
heterogeneity with changes in the indentation response along the same loading
curve, and these contributions cannot be separated here. Interpolation
creates correlated estimates, not additional
measurements, and changes both cluster weighting and shell geometry. The
image comparison is further limited by uncertain registration, surface versus
depth response, screening choices and the indentation interaction volume.
Neither grid is a validated 3D phase map, and this single example cannot
establish a general ranking of methods.

The third feature and the volumetric domain should also be interpreted
separately. In a 3D volume, KAMM is calculated over three-dimensional
neighbors, then combined with E and H as the three clustering coordinates.
Neither the dimensionality of this feature vector nor the appearance of a
rendered volume establishes physical phase identity. A segmented volume is
not automatically a statistically representative volume element: RVE size
must be assessed against the material's microstructural statistics and
target property \cite{kanit2003}.

\section{Conclusion}

This manuscript defines KAMM on exact 3D Manhattan shells and documents a
reproducible synthetic volumetric-map example using the resulting
\((E,H,\KAMM)\) features. The example illustrates the calculation and
visualization pipeline and quantifies agreement with a generated geometry
mask, but it does not validate material phase recovery. At nominal noise
the baseline performs better in both tested contrast settings; at high
noise, the low-contrast comparison is metric-dependent. An extended
fixed-weight sweep shows improvements in some very-low-contrast synthetic
conditions, with outcomes depending on noise, shell order, and weight.
The shuffled control indicates that alignment matters in those conditions
but does not isolate the role of spatial information from feature correlation.
In the separate distribution study, development-selected 3D KAMM improves
held-out E/H clustering in several conditions, but simple 3D smoothing is
more effective in most tested cases. In one Ni--SiC stack, unit-weight 3D
KAMM has lower agreement than E/H with an approximately registered surface
image proxy on both grids. Linear interpolation changes the results but
does not add spatial resolution. The Ni--SiC stack is an indentation-depth
response, not a physical volume, so lateral heterogeneity and loading-curve
effects are confounded. This single comparison and the synthetic
held-out results do not establish experimental generalization. Independent experimental volumes,
physically appropriate sampling, and reference labels remain necessary to
assess performance.

\section*{Data and code availability}

The synthetic generator, clustering implementation, and figure-generation
and benchmark scripts used for the illustrative example are included in the
accompanying project folder under \texttt{example/}. Per-volume benchmark
scores, spatial-bin counts, weight-study results, and software versions are
included as CSV files, including spatial disagreement counts for each
weight-study configuration, the permutation-level shuffle control, and
development selections and held-out results for the distribution study.
The Ni--SiC position--depth values, clustering results and image comparisons
are included as CSV files; the interpolated stack is provided as an NPZ file.
The original workbook, curve cache and binary
image are available in the TriDiMap repository \cite{tridimap} and are not
copied into this folder. Source-file SHA-256 checksums and software versions
are recorded in the Ni--SiC metrics CSV. The slice-test workbook is also
available in TriDiMap; its coordinate and curve-comparison audit, source
hashes and per-test results are provided in the accompanying folder. The
synthetic generator and original
illustrative figures are adapted from the documented TriDiMap example; the
analysis scripts are included with this manuscript.

\section*{Author contributions}

David Mercier: conceptualization, methodology, software development, and
manuscript preparation.

\section*{Competing interests}

The author declares no competing interests.

\section*{Declaration of AI assistance}

GitHub Copilot was used to assist with drafting and editing the manuscript
and preparing code and analyses. The author is responsible for the final
content.

\bibliographystyle{unsrt}
\bibliography{references}

\end{document}